\documentclass[sigconf]{acmart}

\usepackage[utf8]{inputenc}
\usepackage[T1]{fontenc}
\usepackage[english]{babel}
\usepackage{CJKutf8}

\newcommand{\cnquote}[1]{\begin{CJK*}{UTF8}{gbsn}#1\end{CJK*}}

\usepackage{listings}
\usepackage{xcolor}
\AtBeginDocument{%
  }

\copyrightyear{2026}
\acmYear{2026}
\setcopyright{cc}
\setcctype{by}
\acmConference[HAI '26]{Proceedings of the 14th International Conference on Human-Agent Interaction}{November 16--19, 2026}{Osaka, Japan}
\acmBooktitle{Proceedings of the 14th International Conference on Human-Agent Interaction (HAI '26), November 16--19, 2026, Osaka, Japan}
\acmDOI{10.1145/3841580.3841591}
\acmISBN{979-8-4007-2575-3/2026/11}

\begin{document}

%%
%% The "title" command has an optional parameter,
%% allowing the author to define a "short title" to be used in page headers.
\title[QGen: Dynamic AI Question Generation During Live Classroom Lectures]{QGen: Dynamic AI Question Generation During Live Classroom Lectures}

%%
%% The "author" command and its associated commands are used to define
%% the authors and their affiliations.
%% Of note is the shared affiliation of the first two authors, and the
%% "authornote" and "authornotemark" commands
%% used to denote shared contribution to the research.
\author{Brennan Jones}
\email{Brennan.Jones@xjtlu.edu.cn}
\orcid{0000-0002-8664-3191}
\affiliation{
  \department{Academy of Artificial Intelligence and Advanced Technology}
  \institution{Xi'an Jiaotong-Liverpool University}
  \city{Suzhou}
  \state{Jiangsu}
  \country{China}
}

\author{Erick Purwanto}
\email{Erick.Purwanto@xjtlu.edu.cn}
\orcid{0000-0001-6497-6721}
\authornote{Corresponding author.}
\affiliation{
  \department{Academy of Artificial Intelligence and Advanced Technology}
  \institution{Xi'an Jiaotong-Liverpool University}
  \city{Suzhou}
  \state{Jiangsu}
  \country{China}
}

\author{Teng Ma}
\email{Teng.Ma@xjtlu.edu.cn}
\orcid{0000-0002-1285-8106}
\affiliation{
  \department{Academy of Artificial Intelligence and Advanced Technology}
  \institution{Xi'an Jiaotong-Liverpool University}
  \city{Suzhou}
  \state{Jiangsu}
  \country{China}
}

%%
%% By default, the full list of authors will be used in the page
%% headers. Often, this list is too long, and will overlap
%% other information printed in the page headers. This command allows
%% the author to define a more concise list
%% of authors' names for this purpose.
% \renewcommand{\shortauthors}{Jones, Purwanto, and Ma}
\renewcommand{\shortauthors}{Brennan Jones, Erick Purwanto, and Teng Ma}
%% No italics, no superscripts, not anonymous
%% Use footnote or author note to identify equal contribution, shared contribution, and/or contact author info

%%
%% The abstract is a short summary of the work to be presented in the
%% article.
\begin{abstract}
  University students occasionally struggle to ask questions in class. While AI can support learning, little is known about how it can support in-class question asking. We developed an AI system that generates questions in real time from lecture content and a mobile interface that allows students to view, vote on, and submit their own questions alongside AI-generated ones. We deployed this system in four computer-science lectures, and found that AI-generated questions helped students consider lecture content from different perspectives. For some, this prompted deeper reflection on what to ask. However, others reported reduced motivation to form their own questions, suggesting risks of overreliance. Although students found the AI helpful, they more frequently voted for questions asked by their peers, revealing a gap between AI-generated questions and students' in-the-moment learning needs. We provide design recommendations for systems that promote interactive collaboration with AI and scaffold question asking without undermining student agency.
\end{abstract}

%%
%% The code below is generated by the tool at http://dl.acm.org/ccs.cfm.
%% Please copy and paste the code instead of the example below.
%%


%%
%% Keywords. The author(s) should pick words that accurately describe
%% the work being presented. Separate the keywords with commas.
%%


%%
%% This command processes the author and affiliation and title
%% information and builds the first part of the formatted document.
%%
\maketitle

\section{Introduction}

University students sometimes struggle to ask questions in class because they lack communication confidence or are unsure what to ask. For some, this difficulty reflects communication apprehension: even low-stakes participation can feel socially risky, leading students to avoid speaking publicly~\cite{McCroskey1977OralCommunicationApprehension}. In multilingual classrooms, foreign-language anxiety can further increase the perceived cost of ``speaking up,'' as students worry about making mistakes or being misunderstood~\cite{HorwitzHorwitzCope1986ForeignLanguageAnxiety}. In East Asian and Confucian-heritage contexts, norms of deference, harmony, and face can make public questioning feel particularly delicate; classroom ``silence'' may also be interpreted as respect rather than disengagement~\cite{CortazziJin1996CulturesOfLearning, Cheng2000AsianReticence}.

Yet student questions are not optional. Formulating and articulating questions helps learners surface gaps in understanding, refine mental models, and support conceptual change, while also giving instructors a direct window into student thinking~\cite{ChinOsborne2008StudentsQuestions, GraesserPerson1994QuestionAsking}. More broadly, research suggests that shifting students from passive reception to more active and interactive engagement improves learning outcomes~\cite{ChiWylie2014ICAP}, and active-learning approaches outperform traditional lecturing across STEM courses~\cite{FreemanEtAl2014ActiveLearning}.

The challenge is that many university lectures---especially large ones---offer limited time, psychological safety, or scaffolding for students to transform fleeting confusion into an askable question, particularly under rapid, slide-driven pacing~\cite{Caldwell2007Clickers, Freeman2006Anonymity}. This motivates real-time, lightweight supports that help students generate, refine, and share questions without forcing them into the spotlight. Earlier automatic question generation (AQG) systems largely treated questions as products of offline NLP pipelines. A common strategy was to select informative sentences, parse them, and apply hand-built syntactic transformations to produce questions~\cite{LeKojiriPinkwart2014StateOfArt}. Practice-focused AQG often generated multiple-choice items by blanking key terms (e.g., named entities) and proposing distractors using lexical resources or similarity measures~\cite{mitkov-ha-2003-computer}. AQG also produced trigger questions tied to detected key concepts to prompt reflection~\cite{LiuCalvoRus2012GAsks}. However, these approaches assume clean and static input text, so they can miss students’ immediate, context-sensitive curiosities and provide limited support for iterative question co-creation in live lectures.

Recent works bring AQG into classroom time by using LLMs to draft candidate questions directly from transient lecture traces. One recent empirical study uses time-sliced context: instructors segment instruction into short segments, and an LLM generates low-stakes, retrieval-practice multiple-choice questions with distractors. Ins\-tructors then review the items for issues such as multiple correct answers or implausible distractors~\cite{Liu2025EnhancingLLMRetrievalPractice}. Another line of work shows how LLMs can support real-time personalized notetaking from learners’ micronotes~\cite{Huq2025NoTeeline}. Simulation-based work conditions generation on lecture transcripts while specifying structured student personas, producing diverse ques\-tion sty\-les~\cite{cardia-etal-2025-realistic-student-questions}. Another AI-driven system uses a robot to visualize question-asking activity. However, the AI asks questions only after receiving lecture summaries instead of full live transcripts, and students did not speak up even after the robot and system were introduced~\cite{ito2025robot}.

We frame in-class question asking as a metacognitive, generative, and socially situated learning practice. Metacognitively, asking a question requires learners to monitor understanding, identify gaps, and express uncertainty in an actionable form~\cite{Flavell1979Metacognition, Zimmerman2002SelfRegulatedLearner}. As scaffolding, AI-generated questions can make inquiry directions visible, but this support should be calibrated and gradually transferred back to students rather than replacing their own question formulation~\cite{Vygotsky1978MindInSociety, WoodBrunerRoss1976Tutoring}. From the perspective of the ICAP (Interactive, Constructive, Active, and Passive) framework, reading AI-ge\-ne\-rated questions may support active engagement, whereas revising, extending, or debating them can promote constructive and interactive engagement~\cite{ChiWylie2014ICAP}. This framing motivates our design problem: how can AI-generated questions scaffold inquiry during live lectures while preserving students’ agency to formulate, prioritize, and pursue their learning needs?

We developed \textsc{QGen}, an AI system that generates real-time questions from lecture content and displays them alongside student-submitted questions. Through a mobile interface, students can view, submit, and vote on both sources. Across four computer-science lectures, AI-generated questions encouraged reflection and expo\-sed students to different perspectives, sometimes helping them formulate deeper questions. Students preferred peer questions, which better reflected their immediate learning needs, and wanted greater direct interaction with the AI. We therefore offer design recommendations for collaborative scaffolding that supports question asking while preserving student agency.

% We developed an AI system, \textsc{QGen}, that generates and displays questions to the instructor in real-time based on the lecture content, and a mobile UI that allows students to view, vote on, and post their own questions alongside the AI-generated questions. \textsc{QGen} was designed as a technology probe \cite{hutchinson_technology_2003} to explore how AI-ge\-ne\-ra\-ted questions might shape students' question-asking practices during university lectures.

% We deployed \textsc{QGen} in four computer-science lectures, and students expressed that AI-generated questions helped students think about the lecture content from different perspectives. For some, this encouraged them to think more deeply about what to ask. For others, however, this discouraged forming one's own questions, indicating overreliance on the AI. Even though many found the AI to be beneficial, students tended to vote for questions asked by their peers, indicating a gap in the AI posing questions that resonated with students' actual learning needs. Students also expressed a desire to interact more with the AI, suggesting a potential benefit of allowing students to collaboratively form questions with the AI.

% We conclude with design recommendations for AI to scaffold students in asking questions and understanding lecture content.

\section{Related Work}

Research on automatic question generation (AQG) has progressively widened its definition of a ``good'' educational question. Early systems treated the question primarily as a text artifact to be produced and evaluated. Heilman and Smith \cite{heilman-smith-2010-good}, for example, used an overgenerate-and-rank pipeline to filter questions with grammatical, semantic, or answerability problems. Lindberg et al. \cite{lindberg-etal-2013-generating} combined semantic-role templates with educator judgments of acceptability, source relatedness, and usefulness, bringing pedagogical fit into the evaluation of generated questions. More recent work has sought finer control over cognitive level \cite{Scaria2024AEQG}, topic \cite{Li2025TopicControlledQG}, and contextual grounding through in-context learning and retrieval augmentation \cite{Maity2025ICLRAGQG}. A complementary line of research models the questions students themselves might ask. Ros et al. \cite{ros-etal-2022-generation} paired MOOC transcript windows with contemporaneous student questions and formulated answer-agnostic generation, showing that student inquiry often extends beyond information recoverable from the immediately surrounding transcript. E-QGen \cite{ijcai2024p996} generates anticipa\-ted student inquiries from a lecture abstract via a synthesized lecture script, while Cardia et al. \cite{cardia-etal-2025-realistic-student-questions} used student personas to produce questions that instructors found difficult to distinguish from human-authored ones. This work moves AQG toward pedagogically plausible and student-like inquiry. However, the questions are still largely prepared outside the social flow of a live class. For \textsc{QGen}, relevance is not only a property of the generated text; it is also a situated relationship between the question, the unfolding lecture, and learners' in-the-moment uncertainty.

HCI research shifts attention from what AI generates to how learners and educators work with its output. DAPIE \cite{lee2023dapie} turns children's why/how questions into stepwise explanatory dialogues, allowing learners to probe and refine an explanation rather than accept a single response. ReadingQuizMaker \cite{lu2023readingquizmaker} and TutorCraftEase \cite{kang2025tutorcraftease} similarly treat generated questions as editable candidates: AI initiates the process, but educators review, revise, and retain responsibility for the final result. This interactional view is increasingly expressed through feedback loops that connect conversation to evidence learners can inspect and act upon. CourseAssist \cite{feng2024courseassist} grounds tutoring in course materials and decomposes student requests to provide course-specific support. VisualCodeChat \cite{li2025visualcodemooc} integrates agentic exercises and dynamically generated algorithm visualizations, so conversational guidance is tied to representations that learners can examine. Wu et al. \cite{wu2025tracemate} connect contextual explanations and code suggestions to autograder feedback, while Li et al. \cite{li2026roboblockly} combine block programming, pedagogical dialogue, and embodied robot execution to make program behavior tangible while preserving learner control. These systems share an important principle: AI support becomes more educationally productive when learners can interrogate it, compare it with observable evidence, and decide how to revise their own work. \textsc{QGen} addresses an earlier and less structured point in this process. During a lecture, students may not yet have a code artifact, diagnosis, or even a well-formed question. The design challenge is therefore to make possible directions for inquiry visible without making the AI's formulation so complete that it substitutes for the learner's own metacognitive work.

\begin{figure*}
    \centering
    \includegraphics[width=0.68\linewidth]{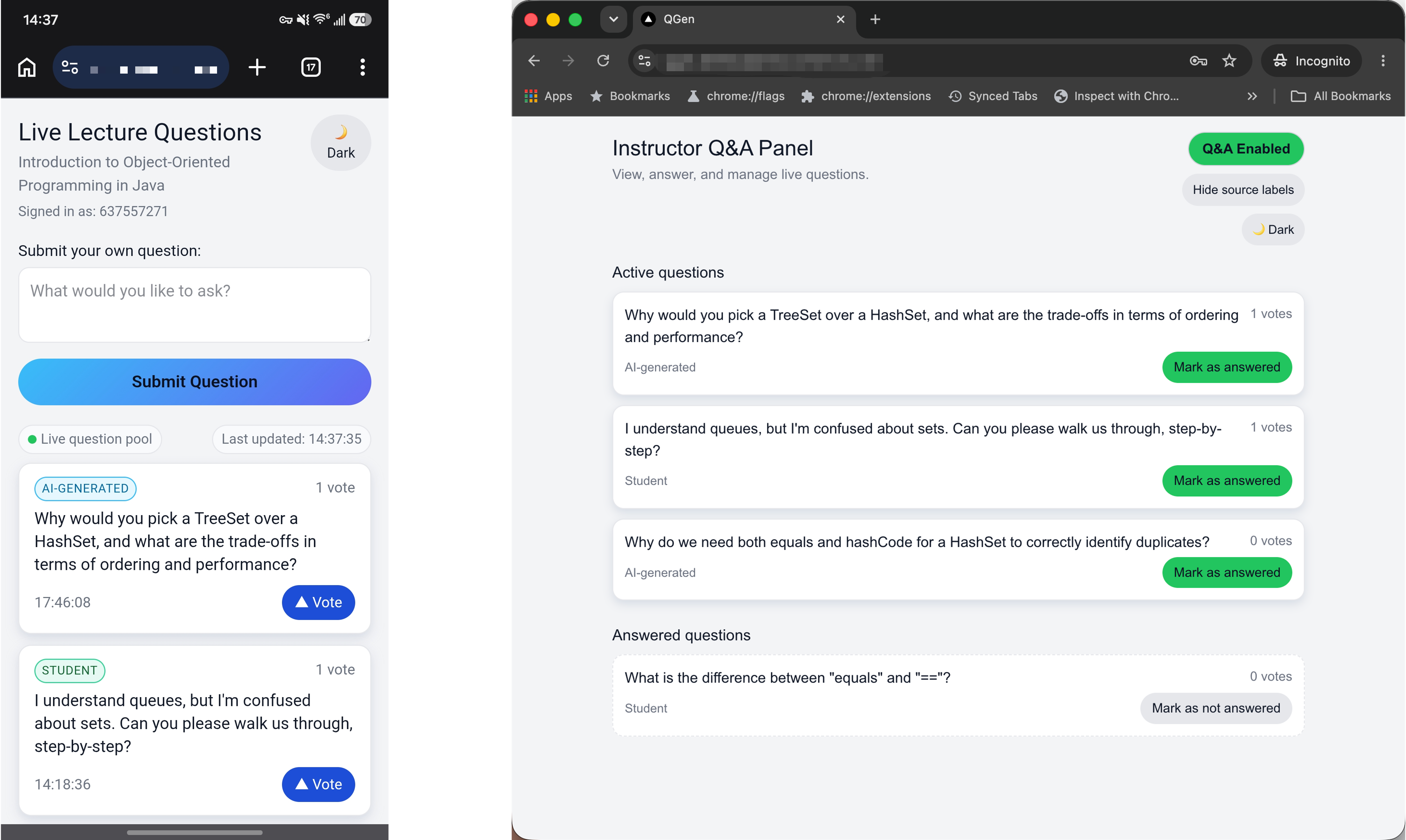}
    \caption{The student-facing (left) and instructor-facing (right) interfaces of the \textsc{QGen} system.}
    \Description{The student-facing (left) and instructor-facing (right) interfaces of the \textsc{QGen} system.}
    \label{fig:interface-screenshots}
\end{figure*}

That challenge is intensified in classrooms because asking a question is not only an individual sensemaking activity, but also a social act. Systems that adopt peer-like roles show how an agent's presence can shape participation. ClassMeta \cite{liu2024classmeta}, for example, uses a virtual classmate to model participation and help break the ice in VR classrooms. Maiti and Goel \cite{maiti2025criticalquestions} found that sustained interaction with the Jill Watson instructional partner corresponded with an increase in higher-order, Bloom-aligned student questions, suggesting that AI can influence learners' inquiry practices as well as provide information. Other work emphasizes the grounding and oversight required when AI enters an instructional setting. Inoue et al. \cite{Inoue0KS23} generate critical-thinking questions from lecture-slide structure and recommend relevant slides that learners can use to develop their inquiries. Miroyan et al. \cite{MiroyanMJRN25} evaluate responses to live student questions with teaching-assistant feedback, while O\-ver\-sight in Action \cite{QiaoDennyGiacaman2025Oversight} requires an instructor to review course-gro\-un\-ded LLM drafts before they are posted. Ito et al. \cite{ito2025robot} brought question generation into the physical classroom through an LLM-driven robot whose timing and question types were controlled by the instructor. Although the robot supported engaging exchanges and reflection, students themselves still rarely asked questions, and some lower-level prompts were experienced as disruptive. These studies show that a plausible educational question can still be ineffective if it appears at the wrong time, assumes too much authority, or fails to reflect the group's needs. \textsc{QGen} therefore places AI-generated questions within a shared, instructor-facilitated process: their source remains visible, students can compare them with peer questions and vote on their relevance, and students retain a direct channel for expressing concerns the AI has not captured.

Taken together, prior work shows that live AI-supported questioning requires pedagogically plausible questions, interactions that preserve learner agency, and integration with classroom timing and social dynamics. Yet little research examines these requirements together by placing AI-generated questions alongside stu\-dent-authored questions during a live lecture. \textsc{QGen} investigates this intersection.

\section{QGen System Design}

We designed \textsc{QGen}
% (\autoref{fig:system-design-diagram})
as a technology probe \cite{hutchinson_technology_2003} to explore how AI-generated questions might shape students' question-asking practices during university lectures. Rather than embodying a finalized or optimized design, \textsc{QGen} was developed as a functional prototype to enable in-situ study of whether AI-generated questions (1) encourage students to ask their own questions, (2) help students reflect on what questions they might ask, and (3) prompt students to consider lecture material from alternative perspectives.

\begin{figure*}
    \centering
    \includegraphics[width=0.99\linewidth]{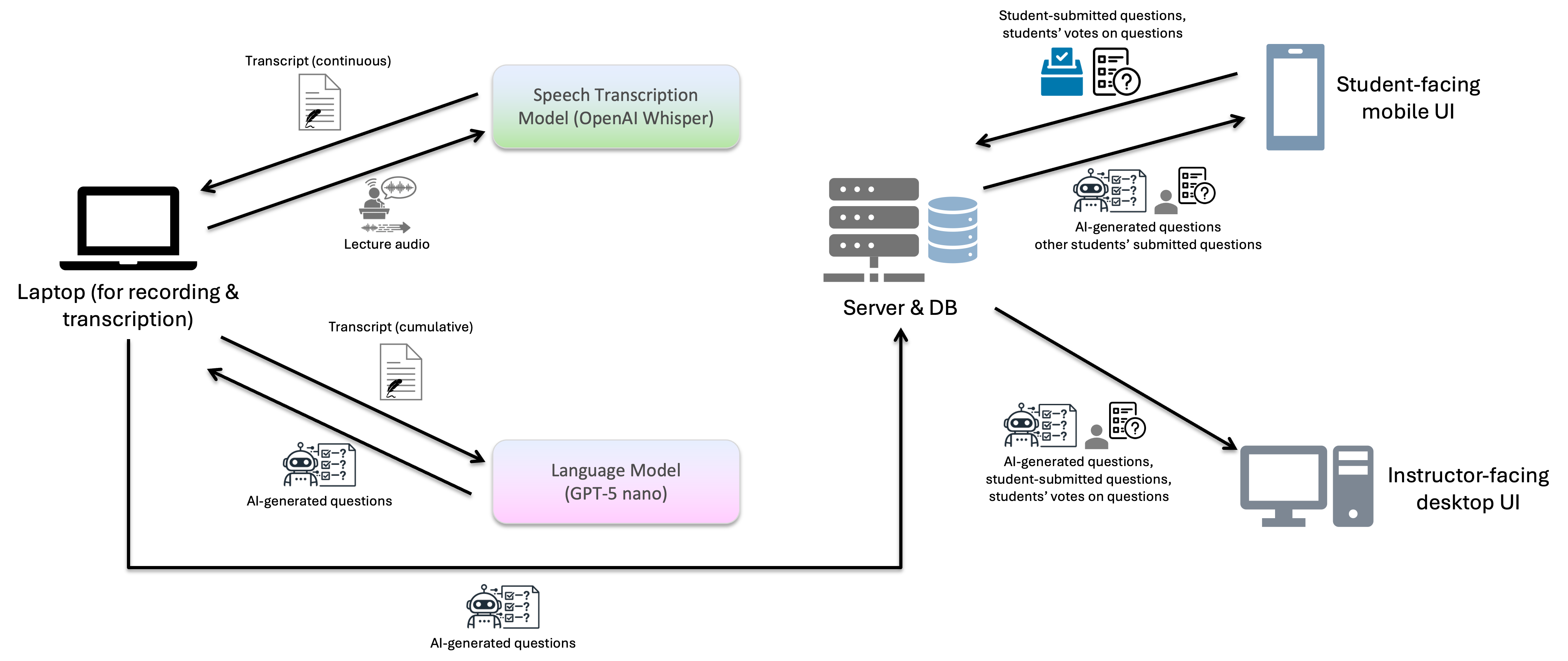}
    \caption{An overview of the \textsc{QGen} system architecture.}
    \Description{An overview of the \textsc{QGen} system architecture.}
    \label{fig:system-implementation-diagram}
\end{figure*}

\textsc{QGen} generates questions dynamically during class lectures by recording and transcribing the instructor's speech in real-time and periodically prompting an LLM to generate questions using the cumulative lecture transcript. The system consists of three main components:
\begin{enumerate}
    \item An AI component that captures and continuously transcribes audio of the instructor's speech in real-time (captured from a wireless microphone that the instructor wears) and uses this continuously-updating transcript to periodically (i.e., once every two-and-a-half minutes) generate questions for the instructor from the perspective of a student.
    \item A student-facing mobile web interface (\autoref{fig:interface-screenshots}, left) that allows students to view, vote on, and submit their own questions to the question pool in addition to the AI-generated questions.
    \item An instructor-facing web interface (\autoref{fig:interface-screenshots}, right) that allows the instructor to review the questions in the pool (including student-submitted questions, AI-generated questions, and the number of votes each question has) and mark questions as answered whenever the instructor chooses to answer them.
\end{enumerate}

The student-facing web interface is designed to be mobile friendly and easily accessed on students' personal devices (students can choose to access it on the browser of their smartphone, laptop, or tablet by scanning a QR code or entering a URL). A student logs in by entering their student ID number, which brings them to a screen where they can see the list of questions currently in the question pool. Each student can type in and submit their own questions and vote on as many questions as they want (including their own question(s), other students' questions, or AI-generated questions). Each student can vote on a single question at most once, and can also `cancel' (i.e., retract) their vote on a question if they wish.

The instructor-facing web interface is similar to the student-facing interface, but it is intended to be used by the instructor on the lecture-podium computer, where they can display the list of questions to the students on the wall display (projector) at the front of the lecture room. The instructor can view the list of questions ordered from top-to-bottom based on the number of votes (highest-voted questions are displayed at the top) and mark questions as `answered', where they are then removed from the question pool and moved to a different section of the interface (the instructor may also `unanswer', i.e., unmark a question as answered, moving it back to the question pool and restoring its previous state).

On both the student- and instructor-facing interfaces, each question is presented with a label that indicates whether it was written by a student or generated by AI. These labels do not indicate \textit{which} student submitted a question; only whether a question was submitted by a student or generated by AI.

\textsc{QGen} was designed around the principle that AI-generated questions should scaffold, rather than replace, student inquiry. Its periodic AI-generated questions model possible lines of questioning that students can review, compare with their own understanding, and use as starting points for deeper inquiry. The student-facing interface preserves learner agency by allowing students to submit and vote on questions. The shared question pool also supports engagement: students can identify which questions peers value, instructors can address collectively prioritized needs, and AI-ge\-ne\-ra\-ted questions can lower the initial barrier to participation.
% Thus, \textsc{QGen} functions not only as an AQG system, but also as a classroom scaffold for metacognitive monitoring, peer visibility, and sensemaking.

\subsection{System Implementation}

\autoref{fig:system-implementation-diagram} outlines the system implementation. The instructor- and student-facing web interfaces are hosted on Vercel and implemented in JavaScript using React.js. Questions and students' votes on questions are stored on a remote SQL database. Meanwhile, audio capture and transcription are handled by a laptop in the lecture room, and the instructor wears a wireless microphone that captures their voice and is wirelessly connected to the laptop. A Python script running on the laptop records the audio in overlapping 30-second segments (with 0.5-1 second of overlap each), filters these using voice-activity detection, then uploads these segments to OpenAI's Whisper \cite{pmlr-v202-radford23a} model (using OpenAI's API service) for transcription. Our internal testing of Whisper in our prototype revealed approximately 90--95\% accuracy in transcribing pre-recorded lecture videos recorded by instructors in our department, and where transcription errors did occur, these were minor enough to not affect the overall quality of the questions generated by \textsc{QGen}. The text of the transcription result is then appended to the continuous lecture transcript, which is stored as a \texttt{.txt} file on the laptop. If the system is restarted mid-lecture (e.g., due to a crash or connectivity issue), it reloads the existing transcript and continues appending new content. At fixed intervals (once per two-and-a-half minutes), the laptop prompts GPT-5 nano (also using OpenAI's API service) with the full lecture transcript accumulated so far, along with a list of previously generated questions. The model is instructed to generate up to three new questions that either clarify potentially unclear content or invite reflection on the lecture material. See the supplementary materials for the full LLM prompt. Once the questions are generated, the laptop then writes these questions to the SQL database, and the student- and instructor-facing interfaces then display these questions.

\section{Study Method: Deployment in Computer Science Lectures}
\label{sec:study}

Our goal was to explore and understand how AI can help students pose their own questions and reflect on learning material in classroom lectures. This study was approved by our university's research ethics review panel. Our research questions were as follows:

\begin{enumerate}
    \item How can an AI system that generates questions in live lectures affect students' learning experiences, including the ty\-pes of questions that students ask and the ways they reflect on the learning material?
    \item What are students' perceptions of an AI system that generates questions in live lectures?
    \item What are students' interaction needs from an AI system that helps them construct questions and reflect on lecture material?
\end{enumerate}

% We deployed this experimental prototype system in four CPT111 lectures to explore how AI can help students pose their own questions and reflect on the learning material.

\subsection{Setting and Participants}
\label{sec:setting}

The deployment spanned four second-year undergraduate compu\-ter-science lectures, each two-hours long, at a university in China. The four lectures were delivered to two class groups (one with 254 students and another with 208 students) taking the same course (\textit{``Introduction to Object-Oriented Programming in Java''}) and delivered across two weeks. Each class group learned the same content as the other during each week of the deployment.

In this course, before the \textsc{QGen} deployment, students normally had opportunities to ask questions both during and immediately after the lecture. Because of the class sizes, however, the students usually did not ask questions during the lecture, but on average about 5--10 students tended to ask questions immediately after each lecture by approaching the instructor once the lecture has ended.

% Across all lecture sections, the instructor followed a consistent rhythm that integrated \textsc{QGen} at natural stopping points without fully restructuring the lecture format.

In each lecture during the deployment, the instructor presented material for approximately 10--15 minutes until reaching a natural stopping point in the material. At this point, the instructor paused, displayed the instructor-facing interface with the list of questions on the projector, and gave students an opportunity to open the student-facing interface, read through the questions in the pool (including the AI-generated questions and those submitted by other students), submit questions of their own, and vote on questions.

After the submission and voting period, the instructor reviewed the ranked list and answered the two highest-voted questions that were relevant to the material just discussed. The instructor then marked addressed questions as answered, removing them from the student view while preserving them for the instructor's own reference. The lecture then continued with the next micro-lecture segment, repeating this cycle as time permitted.

During each lecture, a researcher on our team monitored the live transcription produced in real-time by \textsc{QGen} using the Whisper model to verify the quality of the transcription, and confirmed that no major transcription errors occurred during the deployment.

\subsection{Data Collection and Analysis}
\label{sec:data-collection}

At the end of the four-lecture deployment, students were invited to complete a survey about their experience with \textsc{QGen}, where they answered questions about their perceptions of AI-generated versus student-submitted questions and how the system shaped their own question asking and voting (see the supplementary materials for the full question list). A total of 215 students (each indicated as \textit{`P\#'} in the Findings) completed the survey. Students were allowed to answer the survey questions in English or Chinese.
% Students who indicated willingness to participate further were invited to take part in follow-up interviews.

We collected quantitative data to compare students' question voting patterns, preferences for voting for questions from other students vs. AI, and perceptions of questions from other students vs. AI reflecting one's learning needs. We compared students' vote counts on other students' questions vs. AI-generated questions using a negative binomial generalized linear mixed model with question source as a fixed effect and lecture session as a random intercept. This accounts for the count nature of the vote data and the clustering of questions within lecture sessions. Because the number of lecture sessions was small, we also inspected session-level mean differences as a sensitivity check.
% Further, we compared students' mean \textit{reported} tendencies to voting on AI-generated questions vs. other students' questions and students' mean perceptions of AI-generated vs. other students' questions reflecting one's learning needs using Wilcoxon signed-rank tests, as the data for each of these were not normally distributed.

We also collected qualitative open-ended responses on students' experiences and perceptions. We analysed the open-ended responses using thematic analysis \cite{braun_using_2006} to characterize how AI-generated questions shaped students' reflection, question formulation, motivation, and perceived agency, as well as how students evaluated the fit of AI-generated questions to their in-the-moment learning needs.

\begin{table*}[]
\begin{tabular}{l|l}
\textbf{Question Category} & \textbf{Definition}                                                                             \\ \hline
Application                & Questions about application, implementation, troubleshooting, etc.                              \\
Assessments                & Questions about course assessments or requirements (e.g., exams, assignments, labs, etc.).      \\
Clarification              & Questions seeking clarification or more details on something already taught/covered.            \\
Conceptual                 & Conceptual questions about underlying principles, relationships, mechanisms, or deeper meaning. \\
Metacognitive              & Questions about learning strategies.                                                            \\
Speculation                & Questions about hypothetical scenarios, consequences, or broader implications.                  \\
Unrelated                  & Questions completely unrelated to the learning material.                                       
\end{tabular}
\caption{The codebook of question types used to categorize questions posed by students and the AI.}
\label{tab:question_categories}
\end{table*}

Lastly, we coded the types of questions asked by students and generated by AI. The first two authors developed an initial codebook (\autoref{tab:question_categories}), coded the questions into categories independently using this codebook, then iteratively discussed and refined their codes until they reached 100\% agreement. We report on the categories of questions posed by students and AI as well as their relationships to students' learning needs in \autoref{subsection:question_types}.

% We collected the following data:

% \begin{itemize}
%     \item \textbf{Questionnaire responses.} We analysed responses descriptively and used non-parametric paired comparisons where appropriate to compare students' reported tendencies (e.g., preferences for voting on different question sources).
%     \item \textbf{Interviews and open-ended responses.} We conducted a thematic analysis to characterize how AI-generated questions shaped students' reflection, question formulation, motivation, and perceived agency, as well as how students evaluated the fit of AI-generated questions to their in-the-moment learning needs.
% \end{itemize}

\section{Findings}

\subsection{Metacognition, Reflection of Learning Content, and Overreliance}

Students reported positive opinions about the Q\&A system and the AI-generated questions. Many students (e.g., P6, P17, P39, P96, P153) expressed that AI-generated questions helped them think about the learning content from different perspectives. For some, this helped them reflect on their own learning, including what they already knew about the course content and what knowledge they were still struggling to understand.

% \begin{quote}
%     \textit{``Seeing AI-generated questions prompted me to think about the content from new or different perspectives.''} --- P96
% \end{quote}

\begin{quote}
    \textit{``AI will ask questions in combination with the content of the class, which usually allows me to think about what I have learned independently.''} --- P13
\end{quote}

% \begin{quote}
%     \textit{``The questions generated by AI will remind me to pay attention to the details of the course content.''} --- P114
% \end{quote}

% \begin{quote}
%     \textit{``[The questions] provide[d] different points of view.''} --- P6
% \end{quote}

% \begin{quote}
%     \textit{``It help[ed] me to think through various perspectives.''} --- P17
% \end{quote}

% \begin{quote}
%     \textit{``It tells me how to think in other ways.''} --- P39
% \end{quote}

% \begin{quote}
%     \textit{``AI-generated questions felt more useful because they systematically covered key lecture concepts and technical details, while student-submitted questions were often scattered and less aligned with my learning needs.''} --- P153
% \end{quote}

For others, this encouraged them to think more deeply about their own questions to ask.

\begin{quote}
    \textit{``AI can generate questions from more angles and provide me with different perspectives to assist me in asking my own questions.''} [Original: \cnquote{``AI能从更多角度生成问题，为我提供不同的思考角度，以此辅助我提出自己的问题。''}] --- P51
\end{quote}

% \begin{quote}
%     \textit{``It gave me a reference and extended my thinking.''} [Original: \cnquote{``给了我参考，引申思考。''}] --- P112
% \end{quote}

% \begin{quote}
%     \textit{``I will unconsciously follow the questions raised by AI and ask questions along its lines.''} --- P13
% \end{quote}

Some students were even motivated to ask their own questions simply by the mere presence of the AI-generated questions---e.g., expressing that they wanted to ``compete'' with the AI.

\begin{quote}
    \textit{``AI-generated questions act as 'icebreakers'. When there is already a question on the screen, I feel that the mental barrier to submitting a question is lowered and I no longer worry about being the first to ask a question.''} [Original: \cnquote{``AI 生成的问题起到了`破冰'的作用。当屏幕上已经有问题存在时，我会感觉提交问题的心理门槛降低了，不再担心成为第一个提问的人。''}] --- P24
\end{quote}

% \begin{quote}
%     \textit{``If you see others ask the questions, you will not feel nervous. Some of the questions have good points and remind me [of] something I have noticed but don't think [of] deeply.''} --- P92
% \end{quote}

While this was the case, some students felt that the AI-generated questions discouraged them from asking their own questions. For instance, the mere presence of AI-generated questions resulted in some students becoming less motivated to ask questions of their own, either because they feel they can `relax' while the AI asks questions or they feel that the AI is already asking the types of questions they want to ask. Please see the attached supplementary materials for a list of the survey questions asked.

\begin{quote}
    \textit{``My subconscious will think that AI will ask questions anyway, so can I relax a little?''} --- P13
\end{quote}

% \begin{quote}
%     \textit{``Because sometimes my idea will be pointed out by AI-generated questions.''} --- P43
% \end{quote}

% \begin{quote}
%     \textit{``The AI-generated questions might have inspired me a bit, but they hardly affected whether I asked or not.''} [Original: \cnquote{``AI生成的问题可能会给我一些启发，但是几乎不会影响我是否提问。''}] --- P79
% \end{quote}

While some students expressed that the AI-generated questions helped them reflect more deeply on the material and come up with more of their own questions, others felt that the AI limited their own creativity in coming up with their own questions, as if it gave them tunnel vision.

\begin{quote}
    \textit{``AI-generated questions can give you a clear thinking structure, but \textbf{they can also limit your own exploration}, making it either easier or harder to ask your own questions.''} --- P80
\end{quote}

\begin{quote}
    \textit{``Because AI may cover some more complex questions, which makes me to think about them rather than try to ask my own questions.''} --- P78
\end{quote}

These responses reveal a limitation of AI scaffolding: when the scaffold appears too complete, students may treat it as a substitute for their own inquiry. This creates a tension between support and agency. AI-generated questions may be most productive when they support students’ sense of competence while preserving autonomy over what to ask and how to ask it~\cite{RyanDeci2000SelfDetermination}.

\subsection{Question Types and Alignment with Learning Needs}
\label{subsection:question_types}

\begin{figure*}
    \centering
    \includegraphics[width=\linewidth]{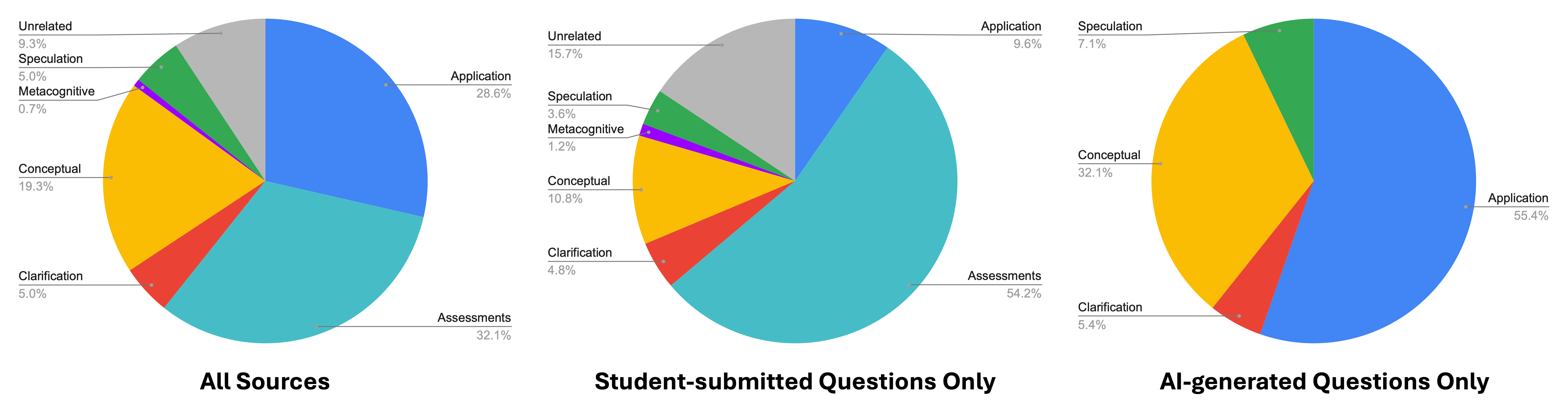}
    \caption{The distribution of question types from all sources (left), submitted by students (centre), and generated by AI (right).}
    \Description{The distribution of question types overall (left), submitted by students (centre), and generated by AI (right).}
    \label{fig:question-types-all-questions}
\end{figure*}

\begin{figure*}
    \centering
    \includegraphics[width=\linewidth]{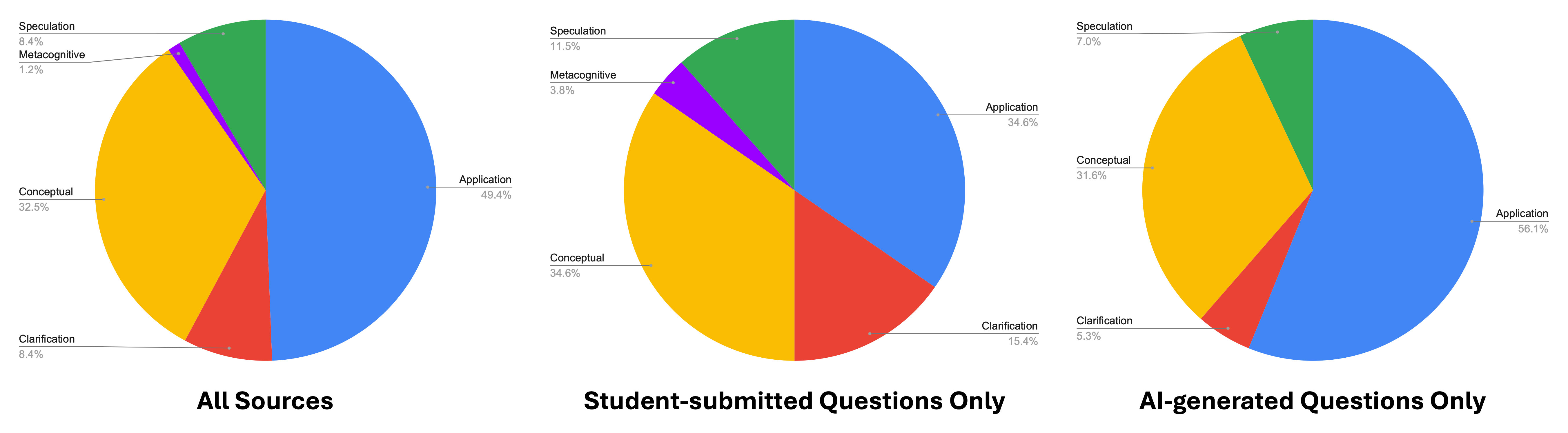}
    \caption{The distribution of question types from all sources (left), submitted by students (centre), and generated by AI (right); \textit{excluding} questions related to assessments and questions unrelated to the course topic.}
    \Description{The distribution of question types from all sources (left), submitted by students (centre), and generated by AI (right); excluding questions related to assessments and questions unrelated to the course topic.}
    \label{fig:question-types-no-unrelated-or-assessment}
\end{figure*}

Across the four lectures, students asked a total of 84 questions, while the AI posed a total of 57 questions (thus, the total number of questions across all four lectures was 141).

Students felt that the AI-generated questions were at times too advanced or focused on the wrong details of the lecture content.

% \begin{quote}
%     \textit{``I feel the AI's questions are very advanced.''} [Original: \cnquote{``感觉AI的问题很高级。''}] --- P8
% \end{quote}

\begin{quote}
    \textit{``A few AI-generated questions were confusing and irrelevant because they focused on overly niche technical details that were not mentioned or emphasized in the lecture.''} --- P153
\end{quote}

% \begin{quote}
%     \textit{``Sometimes it asks questions I hadn't considered, but it is also very general.''} [Original: \cnquote{``有的时候会问一些没考虑到的问题，但是也很笼统。''}] --- P79
% \end{quote}

% \begin{quote}
%     \textit{``Sometimes the questions posed by AI are rather abstract.''} --- P114
% \end{quote}

Many expressed that they found student-submitted questions to be often more relevant than the ones generated by AI, expressing that students' questions tended to better reflect the in-the-moment needs of students and consider the context of the entire course rather than just the single lecture.

\begin{quote}
    \textit{``Questions submitted by students are more useful to me. Because classmates' questions often reflect real bottlenecks or logical contradictions we encounter in the actual understanding process, while AI questions are sometimes too perfect or textbookish and lack relevance.''} [Original: \cnquote{``学生提交的问题对我更有用。因为同学的问题往往反映了我们在实际理解过程中遇到的真实瓶颈或逻辑矛盾，而 AI 的问题有时过于完美或教科书化，缺乏针对性。''}] --- P24
\end{quote}

\begin{quote}
    \textit{``AI questions are more focused on the classroom, and students' questions are more focused on the actual situation.''} [Original: \cnquote{``都有，AI生成的问题更聚焦课堂，同学的提问更聚焦实际情况。''}] --- P43
\end{quote}

% \begin{quote}
%     \textit{``Students, because they all think from a human perspective.''} [Original: \cnquote{``学生，因为都是从人的角度思考。''}] --- P48
% \end{quote}

% \begin{quote}
%     \textit{``Students' questions. Because some AI-generated questions may be more difficult for me to understand.''} --- P78
% \end{quote}

% \begin{quote}
%     \textit{``Student-submitted questions often feel more useful because they reflect real misunderstandings and genuine curiosity, making them easier to relate to and more aligned with what learners actually need.''} --- P80
% \end{quote}

% \begin{quote}
%     \textit{``The questions raised by the students are often those that I am more concerned about.''} --- P114
% \end{quote}

% \begin{quote}
%     \textit{``I think students' questions are more helpful, which makes me understand what the students are thinking, whether I can think of these questions and why I didn't think of them. This usually helps me to develop classic thinking.''} --- P13
% \end{quote}

This was reflected by students' voting patterns. AI questions received on average (raw mean) 0.9 votes each (SD = 1.8), while student-submitted questions received on average (raw mean) 4.6 votes each (SD = 7.0). A negative binomial generalized linear mixed model with question source as a fixed effect and lecture session as a random intercept revealed a model-estimated mean vote count of 4.4 for student-submitted questions and 0.8 for AI-generated questions, and a significant effect of question source (p < .001).

% This was also reflected by students' responses to the survey items \textit{``I tended to vote for AI-generated questions''} and \textit{``I tended to vote for other students' questions''}---students expressed voting for other students' questions more (M = 3.7, SD = 1.0) than AI-generated ones (M = 3.2, SD = 1.1). A Wilcoxon signed-rank test reveals this difference to be statistically significant (Z = -6.394, p < 0.001).

% Further, participants tended to find the questions asked by other students to be more similar to the types of questions they would normally ask themselves. This was reflected by students' responses to the survey items \textit{``I felt that the AI-generated questions were similar to the types of questions I would ask''} (M = 3.3, SD = 1.1) and \textit{``I felt that the other students' questions were similar to the types of questions I would ask''} (M = 3.6, SD = 1.0). A Wilcoxon signed-rank test reveals this difference to be statistically significant (Z = -4.366, p < 0.001).

Additionally, comparing the types of questions that students asked vs. those that the AI asked (see \autoref{fig:question-types-all-questions}), we found that students were more likely to ask questions related to assessments (upcoming exams and assignments), and occasionally questions unrelated to the course topic (e.g., playfully interacting with the \textsc{QGen} system). These questions together accounted for 69.9\% of all questions asked by students, and 0\% of the questions posed by AI. Given this, we were also interested in what types of questions students asked and voted for when \textit{excluding} assessment-related and topic-unrelated questions---i.e., if students were not under pressure from course assessments and were strictly focused on learning, then what types of questions would they ask and vote for? When removing these questions (resulting in a new total of 26 questions asked by students and 57 questions asked by the AI; see \autoref{fig:question-types-no-unrelated-or-assessment}), we found that student-submitted and AI-generated questions appeared to more closely align, but students still appeared more likely to ask `clarification' questions while the AI appeared more likely to ask `application' questions. However, this could be more a reflection of the current configuration of \textsc{QGen} (e.g., how the LLM is prompted to generate questions).

We also redid the analysis of students' voting patterns after removing assessment-related and topic-unrelated questions. In this case, AI-generated questions received on average (raw mean) 0.9 votes each (SD = 1.8), while student-submitted questions received on average (raw mean) 2.7 votes each (SD = 2.9). After fitting a negative binomial generalized linear mixed model with question source as a fixed effect and lecture session as a random intercept, the model-estimated mean vote count was 2.1 for student-submitted questions and 0.9 for AI-generated questions. The effect of question source was still significant (p = .011).

These findings reveal that, with the current AI question-generation system, while AI-generated questions tended to act as good ``icebreakers'' and help some students reflect on the lecture material from different perspectives, students still tended to resonate more with the questions raised by other students. This suggests that, while the AI is capable of posing questions that are related to the learning material strictly from a \textit{content} perspective, it still does not yet consider what students are currently struggling with or what their current learning needs or interests are.

\subsection{Interactivity and Human-AI Collaboration}

In its current state, the AI only listens to the instructor's speech and generates questions for the instructor periodically, without further interaction with the students or instructor. Some thought that this setup was too ``rigid'', and several expressed a desire to interact more with the AI beyond this---e.g., to influence the questions that the AI asks.
Given the occasional misalignment between the questions the AI asks and the actual learning needs
% and interests
of students, some wanted to influence the topics that the AI asked about, so that the AI would focus its questions on areas that are at the root of students' confusion.
% rather than on ``overly niche'' areas or ``technical details'' that the students considered unimportant for their learning.

\begin{quote}
    \textit{``Let the AI adjust question topics based on previous user interactions (e.g., if a user struggled with a concept earlier, generate follow-up questions to reinforce it).''} --- P147
\end{quote}

Beyond just asking one-off questions, some wanted the AI to act more akin to `engaging in a conversation' with the instructor---for example, by asking follow-up questions based on the instructor's answers.
% \begin{quote}
%     \textit{``You can let her [the AI] continue to ask questions based on the imperfect points in the teacher's answer.''} [Original: \cnquote{``可以让她【AI】根据老师的回答中没有完善的点继续提问。''}] --- P43
% \end{quote}
Some students also wanted to be able to indicate to the AI which details or aspects to generate follow-up questions on.

\begin{quote}
    \textit{``[The system] didn't allow me to request follow-up questions on a specific detail I cared about. This made it hard to dive deeper into personalized confusion.''} --- P147
\end{quote}

\section{Discussion and Design Recommendations} \label{section:Discussion}

This study highlights both the potential benefits and challenges of deploying AI-generated questions in university lectures. While this study revealed that AI-generated questions could support deep reflection of the learning content for many students, it also revealed risks related to AI overreliance, misalignment with students' needs, and limited human-AI collaboration opportunities. We now discuss design implications and recommendations for AQG systems that promote interactive collaboration with the AI and scaffold question asking, without undermining the student's own agency or reflection of the learning material.

\subsection{Design AI as a Reflective Catalyst}

Our findings suggest that AI-generated questions were valuable for prompting students to reflect on the lecture content from different perspectives, which some students suggested could help inspire them to formulate their own questions. However, some students reported reduced motivation to actively ask their own questions, as they perceived the AI as effectively asking questions for them.

In order to address this challenge of reduced motivation to ask one's own questions, AQG systems can \textbf{frame AI-generated questions as prompts for student reflection} on the learning material, rather than as replacements for students' own questions. Such systems can present AI-generated questions as \textit{examples} or \textit{starting points} for students' own questions, rather than as complete representations of what is worth asking. For example, AQG systems can visually frame AI-generated questions as `possible directions' or `starting prompts' rather than as complete questions. An AI system that encourages students to formulate their own questions can pair these initial question templates or candidates with lightweight prompts such as ``What would \textit{you} ask instead?'' or ``What do you think is missing from this question?''; or it could limit the perceived completeness of AI-generated questions (e.g., by generating intentionally partial or open-ended questions, for the user to fill in more details or decide on a more concrete direction). Such an approach could reframe the student's perception of the AI from being a replacement for students' questions to instead being a metacognitive scaffold, which could in turn address concerns around overreliance while amplifying the student's agency in asking the questions that align with their own needs.

% Designing AI as a reflective catalyst means treating AI-generated questions as prompts for metacognitive monitoring rather than as finished products. One practical implication is to design for ``fading'': early in a lecture or course, the system might provide more complete model questions, but over time it could provide partial question stems, ask students to revise the AI’s wording, or prompt students to identify what is missing. Such designs would align the system with scaffolding principles by gradually shifting responsibility for question formulation back to learners.

\subsection{Use Interaction Signals to Align Questions to Students' Needs, Not Just to Content} \label{subsection:InteractionSignals_AlignToNeeds}

Our study revealed that students' own questions often reflected students' own needs and interests better than the AI-generated questions. In its current setup, \textsc{QGen} simply listens to the instructor's speech and responds by simply generating questions in response to the content of the instructor's speech. While this is a starting point, this simple one-turn interaction fails to consider the group dynamic of the class, nor does it promote a more collaborative or group-centred learning experience where the AI responds to the needs and signals from everyone in the class and the students contribute meaningfully to influencing the AI's questions.

This suggests that the AI should not necessarily try to compete with the student, but rather it should \textbf{make use of cues from the students} (such as students' questions, votes on questions, and other interaction signals) to \textbf{understand and assess students' needs}, and use this understanding to steer its question generation. For example, the AI could use early student-submitted questions to steer or constrain its own generated questions, generate explicit follow-up questions or prompts to students' questions or the instructor's answers, or analyse students' votes on questions to understand students' current learning needs and generate questions that are reflective of these needs. Additionally, students could be given the ability to `mark' parts of the lecture that they are `confused' by or want to enhance their understanding of, in order to signal to the AI to focus its question generation on these contents.
% ---e.g., the student could press a button when they are confused, or highlight parts of the lecture transcript or slides that they want the AI to focus more on.
Such techniques could not only make the AI more attentive to students' needs, but they could also result in an experience that more closely resembles a collaborative `conversation' rather than a limited one-way response to the instructor's teaching that happens independently of students' experiences and contributions.

Interaction signals can also be understood as pedagogical diagnostics. Student questions, votes, confusion markers, and requests for follow-up can reveal what learners are currently able to understand with support. Instead of generating questions solely from instructor speech, future systems could use these signals to estimate where the class is struggling and then generate prompts that are closer to students’ current learning needs.

\subsection{Enable Students to Explicitly Steer AI Question Generation}

The students in our study expressed a desire to influence the questions that the AI asked---e.g., by focusing on specific topics, adjusting question depth, or requesting follow-up questions on points of confusion. This suggests that, rather than treating question generation as a fixed background process, AQG systems should provide explicit mechanisms for students to steer the questions that the AI asks (in addition to the implicit steering through interaction signals suggested in \autoref{subsection:InteractionSignals_AlignToNeeds}). Controls such as selecting question depth, allowing students to select the types of questions to ask (e.g., `speculative', `clarification', `provocative', etc.), or requesting elaboration could serve as potential solutions to this.

\section{Limitations and Future Work}

% While this work provides important insights, it is
This work is
not without its limitations. For one, the deployment was conducted in a single institutional context and limited to four computer-science lectures. Student norms around participation, comfort with technology, and expectations of AI support may differ across disciplines, institutions, class sizes, and cultural settings. As such, findings around students' experiences, perceptions, and behaviours may not generalise directly to other educational contexts. Additionally, the instructor played an active role in pacing Q\&A windows and selecting questions to answer. Different instructor facilitation styles or strategies could lead to different patterns of student engagement and interaction with the AI-generated questions. Lastly, the study focused on short-term classroom use and self-reported perceptions. While these data provide insight into students' experiences and behaviours during lectures, we did not measure longer-term learning outcomes, changes in question-asking skills, or shifts in student agency over time.

% We therefore recommend as future work implementing and incorporating the design recommendations outlined in \autoref{section:Discussion} and conducting longer-term deployments of AI AQG systems across a broader set of educational contexts, including different disciplines and subject areas (e.g., science, humanities, business, arts, etc.), different instructional formats (e.g., online, hybrid classrooms, classes of different sizes), and different cultural contexts.

\section{Conclusion}

This work investigated how AI-generated questions impact students' experiences with question-asking in university lectures. Th\-rough the development and deployment of \textsc{QGen}, we explored students' perceptions of AI-generated questions, their effects on students' own participation in Q\&A, and their impacts on students' learning needs. Our findings show that AI-generated questions can support reflection, perspective-taking, and lower barriers to participation. However, we also uncovered important tensions: some students experienced reduced motivation to formulate their own questions, AI-generated questions were often misaligned with students' in-the-moment learning needs, and the current interaction model limited opportunities for meaningful human–AI collaboration. We therefore recommend, as future design opportunities, reframing the AI as a reflective scaffold rather than as a replacement for students' own question-asking, and leveraging interaction signals to better align AI-generated questions with learners' needs.

\begin{acks}
This work was supported by the Xi'an Jiaotong-Liverpool University Teaching Development Fund. Project ID: TDF2526-R31-294.
\end{acks}

%%
%% The next two lines define the bibliography style to be used, and
%% the bibliography file.
\bibliographystyle{ACM-Reference-Format}
\bibliography{main}
\selectlanguage{english}

\end{document}